\documentclass[aps,prl,reprint,amsmath,amssymb,nofootinbib,nobibnotes]{revtex4-2}
\usepackage{graphicx}
\usepackage{xcolor}
\usepackage{tikz}
\usepackage{hyperref}
\definecolor{accent}{RGB}{0,88,123}
\hypersetup{colorlinks=true,citecolor=accent,linkcolor=accent,urlcolor=accent,
 pdfauthor={Giulio Salvatori},
 pdftitle={The Five-Loop Cusp Anomalous Dimension in Planar N=4 Super Yang-Mills Theory}}
\newcommand{\eps}{\epsilon}
\newcommand{\SYM}{\mathcal N=4}
\newcommand{\dd}{\mathrm d}
\newcommand{\Reg}{\operatorname{Reg}}
\newcommand{\cusp}{\Gamma_{\rm cusp}}
\newcommand{\zft}{\zeta_{5,3}}
\newcommand{\arx}[1]{\href{https://arxiv.org/abs/#1}{arXiv:#1}}
\newcommand{\M}{\mathcal M}
\newcommand{\ii}{\mathrm i}
\begin{document}
\title{The Five-Loop Cusp Anomalous Dimension%
\texorpdfstring{\\}{ }in Planar \texorpdfstring{$\SYM$}{N=4} Super Yang--Mills Theory}
\author{Giulio Salvatori}
\affiliation{School of Natural Sciences, Institute for Advanced Study, Princeton, New Jersey 08540, USA}
\begin{abstract}
We compute the five-loop lightlike cusp anomalous dimension in planar
$\SYM$ super Yang--Mills theory directly from the four-gluon amplitude
in dimensional regularization, using a tropical subtraction scheme that we recently introduced. 
The result agrees with the integrability prediction, including both
terms sensitive to the dressing phase. The extraction requires the
finite part of the four-loop amplitude, which we compute for arbitrary
Euclidean Mandelstam invariants. We verify the Bern--Dixon--Smirnov ansatz and
confirm a very recent prediction by Basso for the four-gluon hard
function through four loops.
\end{abstract}
\maketitle

\setcounter{secnumdepth}{1}
\section{Introduction}

When a hard collision deflects a gluon, the soft radiation it
emits can be described by two lightlike Wilson lines meeting at
a cusp. The cusp anomalous dimension governs the double logarithms
associated with this radiation. It also fixes the coefficient of
$\log J$ in the anomalous dimensions of twist-two operators at
large spin $J$~\cite{KM}. One can thus test a prediction for the
spectrum of a gauge theory by computing a scattering amplitude.

In planar $\SYM$ super Yang--Mills theory the
Beisert--Eden--Staudacher (BES) equation predicts the lightlike
cusp anomalous dimension at any coupling~\cite{BES}. Perturbatively
the same quantity can be extracted from the double infrared pole
in the logarithm of the four-gluon amplitude~\cite{ABDK,BDS}.
At four loops the sign of a single term, proportional to
$\zeta_3^2$, distinguished the predictions with and without
the BES dressing phase~\cite{ES,BES}. Numerical amplitude calculations~\cite{BernFour,obstruction}
favored the BES sign.
Analytic calculations using a lightlike Wilson loop~\cite{HKM}
and the Sudakov form factor~\cite{Huber,Lee} subsequently gave
the full four-loop cusp anomalous dimension, including nonplanar
corrections.

At five loops two distinct terms probe the dressing
phase. Bern, Czakon, Dixon, Kosower, and Smirnov independently
conjectured the full BES value of $\gamma_K^{(5)}$
[Eq.~(7.25) of Ref.~\cite{BernFour}]. In 2007 Bern, Carrasco,
Johansson, and Kosower proposed testing this prediction through
the four-gluon amplitude and constructed its planar integrand~\cite{BCJK}.
The challenge is to integrate it through the double pole, eight
orders beyond the leading divergence in dimensional regularization.

In this Letter we compute the five-loop cusp anomalous dimension
directly from the amplitude, without using integrability as input.
We use the coupling $a=g_{\rm YM}^2N_c/(8\pi^2)=2g^2$ and write
$\gamma_K(a)=\sum_{\ell\geq1}a^\ell\gamma_K^{(\ell)}$ with
$\gamma_K^{(1)}=4$. We find
\begin{equation}
 \boxed{\displaystyle
 \gamma_K^{(5)}=\frac{14192}{175}\zeta_2^4
    +8\zeta_2\zeta_3^2+40\zeta_3\zeta_5 .}
 \label{eq:result}
\end{equation}
Equivalently, $\cusp=\gamma_K/2$ in the convention
$\cusp=4g^2+O(g^4)$. Both dressing-phase terms agree with BES.

The extraction also requires the finite part of the four-loop
amplitude. We compute it for arbitrary Euclidean $s/t$ and verify
the Bern--Dixon--Smirnov (BDS) iteration~\cite{BDS} at four loops,
a test proposed in Ref.~\cite{BernFour}. The dual conformal Ward
identity fixes the angular dependence of the logarithm of the
hard function but leaves an additive constant~\cite{Ward}. Our value
for this constant agrees with Basso's conjecture~\cite{BassoBDS}.

\section{Calculation}

\paragraph*{\texorpdfstring{$\cusp$}{Gamma cusp} from amplitudes.---}
Let $\M$ be the planar color-ordered
four-gluon amplitude divided by its tree value. We work in the
four-dimensional helicity scheme with $D=4-2\eps$ and write
\begin{equation}
 \M=1+\sum_{\ell\geq1}a^\ell M_\ell,\qquad
 \log\M=\sum_{\ell\geq1}a^\ell L_\ell .
 \label{eq:log}
\end{equation}
We measure squared momenta in units of a common scale $\mu^2$,
write $S=-s/\mu^2$, $T=-t/\mu^2$ and work on the Euclidean sheet
$S,T>0$. The measure per loop in these units is
$-\ii e^{\gamma_E\eps}\pi^{-D/2}\dd^D k$.
We denote by $[f(\eps)]_n$ the coefficient of $\eps^n$ in the
Laurent expansion of $f(\eps)$ about $\eps=0$.
Infrared factorization gives~\cite{BDS}
\begin{equation}
 [L_\ell]_{-2}=-\frac{\gamma_K^{(\ell)}}{2\ell^2},
 \qquad [L_\ell]_{p}=0\quad(p<-2).
 \label{eq:ir}
\end{equation}
For instance $M_1=-2/\eps^2+(\log S+\log T)/\eps+O(1)$.

Thus $\gamma_K^{(5)}=-50[L_5]_{-2}$. To determine which orders of
each amplitude enter this coefficient, we expand the logarithm,
\begin{align}
 L_5={}&M_5-M_1 M_4-M_2 M_3+M_1^2 M_3 \notag\\
       &+M_1M_2^2-M_1^3M_2+\tfrac15 M_1^5 .
 \label{eq:logfive}
\end{align}
Since $M_\ell$ starts at $\eps^{-2\ell}$, each product in
Eq.~\eqref{eq:logfive} starts at $\eps^{-10}$. The double pole
therefore requires eight further orders in each factor.
For example, the leading pole of $M_1$ multiplies the finite
part of $M_4$ in $-M_1M_4$, contributing $2[M_4]_0$ to $[L_5]_{-2}$.

It suffices to compute the last required coefficient at each loop
order,
\begin{equation}
 W_\ell=[M_\ell]_{8-2\ell},\qquad 1\leq\ell\leq5 .
 \label{eq:weight}
\end{equation}
Indeed, $M_\ell(rS,rT)=r^{-\ell\eps}M_\ell(S,T)$ implies
\begin{equation}
 [M_\ell]_{p-1}=-\frac{1}{\ell}\mathcal D[M_\ell]_p,
 \qquad \mathcal D=S\partial_S+T\partial_T .
 \label{eq:scale}
\end{equation}
Keeping both scales until after differentiation recovers all lower
orders from the five $W_\ell$. In particular, no value for the
four-loop cusp is needed.

The four-gluon amplitude was integrated through its finite part at
two and three loops in Refs.~\cite{ABDK,BDS}. At four loops Bern
\emph{et al.}~\cite{BernFour} reached $\eps^{-4}$ analytically and
$\eps^{-2}$ numerically. Further four-loop results include the
Higgs-regulated amplitude at $s=t$~\cite{Higgs} and the Regge
limit through next-to-next-to-leading logarithms~\cite{Regge,ReggeLong}.

To extract $\gamma_K^{(5)}$ we need $M_1$ through $\eps^6$,
$M_2$ through $\eps^4$, $M_3$ through $\eps^2$, $M_4$ through
its finite part and $M_5$ through its double pole.
Our starting point is the representation of these amplitudes in
terms of scalar Feynman integrals with numerators. The one-loop
box representation is due to Green, Schwarz, and Brink~\cite{GSB}.
Bern, Rozowsky, and Yan gave the planar two- and three-loop
integrands~\cite{BRY}. At four and five loops we use the
integrands of Refs.~\cite{BernFour,BCJK}, respectively.

We checked the five-loop
sum against the leading single trace of the $D$-dimensional
integrand of Ref.~\cite{BCJR}. All 193 terms agree after
loop-momentum relabeling, without four-dimensional Gram identities.
This constitutes an additional cross-check that the integrand is valid beyond four dimensions.

Sections 1 and 2 of the Supplemental Material report the detailed expressions for the integrands and the definition of the required integrals.

\paragraph*{Evaluating Integrals.---}
We evaluate the required integrals using the undamped tropical subtraction formula,
Eq.~(28) of Ref.~\cite{tss}. An equivalent formula for logarithmic
divergences was independently obtained by Schnetz~\cite{Schnetz}.
The undamped formula removes the geometric restriction
on the divergent fan imposed by the original scheme~\cite{trop}
and expresses each Laurent coefficient in $\eps$ as a sum of
regularized integrals, in the sense of
Deligne~\cite{Deligne}. To compute these regularized integrals
with \texttt{HyperInt}~\cite{Panzer}, one disables the endpoint
divergence checks by setting
\texttt{\_hyper\_check\_divergences} to \texttt{false}.

We can thus extract the required Laurent coefficient directly,
without deriving a system of differential equations for the full
problem. This is particularly useful at five loops. Each
$d$-dimensional cone of divergent scalings~\cite{AHM} contributes
a factor $\eps^{-d}$ times a regularized integral of codimension
$d$. For the double pole $[M_5]_{-2}$ we need only the coefficient
of $\eps^{d-2}$ in the regular part of each contribution.
Terms with $d<2$ drop out, and for $d=2$ we can set $\eps=0$
in the remaining integrand.

Two properties of our integrals ensure that the formula applies.
First, for these planar four-point graphs only the $s$ and $t$
channels contribute to the second Symanzik polynomial. Both
Symanzik polynomials therefore have positive coefficients in the
Euclidean region $s,t<0$. Second, the divergences are at most
logarithmic, as can be checked with the \texttt{STTropicalAnalysis}
routine in \texttt{SubTropica}~\cite{SubTropica}. A newly
released version of the package generates the terms of the undamped
formula for these integrals.

In principle the resulting rational functions times products of
logarithms can be integrated by Brown's method of
hyperlogarithms~\cite{Brown,BrownLR}, implemented in
\texttt{HyperInt} by Panzer~\cite{Panzer}. The obstacle is
\emph{linear reducibility}. One needs an order in which, at every
step, the singular polynomials factor linearly in the next variable.
For many of the integrals we found no such order in the original
Schwinger parameters.
In \hyperref[sec:linear]{Sec.~4} of the Supplemental Material
we sketch the integration-by-parts identities and changes of
variables we used to restore linear reducibility.

We perform the analytic integrations with a private version of
\texttt{HyperFLINT}~\cite{SubTropica}. We express both channels in
hyperlogarithms of $x=S/T$ with letters $0,-1$, using
\begin{equation}
 G(b,w;x)=\int_0^x\frac{\dd t}{t-b}\,G(w;t),\qquad
 G(\varnothing;x)=1,
\end{equation}
and $G(0^k;x)=\log^k(x)/k!$. We shuffle trailing zeros into
$\log x=X-Y$, where $X=\log S$ and $Y=\log T$. The derivative
in Eq.~\eqref{eq:scale} now acts only on explicit powers of $X,Y$.

A remarkable aspect of this calculation is the role played by
general-purpose artificial intelligence, particularly
ChatGPT-6.3 Astra. Given the tropical subtraction formula and the codebase of \texttt{SubTropica} as a starting point, it
developed problem-specific techniques to restore linear reducibility
and overcome intermediate computational bottlenecks. The ability
of a general-purpose system to discover specialized integration
techniques is reminiscent of Sutton's \emph{bitter lesson}~\cite{Sutton}.

\paragraph*{Results.---}
For each $\ell$-loop integral $I$ we report only the highest
required Laurent coefficient $[I]_{8-2\ell}$ as an independent
result. Since $I(rS,rT)=r^{-\ell\eps}I(S,T)$, the same homogeneity
argument as in Eq.~\eqref{eq:scale} gives
\begin{equation*}
 [I]_{p-1}=-\frac{1}{\ell}\mathcal D[I]_p .
\end{equation*}
Iterating this recurrence recovers all lower orders in $\eps$.

The ancillary file \texttt{PlanarN4SYM.zip} contains the amplitudes
$M_1,\ldots,M_5$ through weight eight, together with
$\gamma_K^{(5)}$. For convenience it gives both the highest
required coefficient and the preceding one for each of the eight
four-loop integrals ($\eps^0,\eps^{-1}$) and the 34 five-loop
integrals ($\eps^{-2},\eps^{-3}$).

We checked each integral numerically at two Euclidean kinematic
points by sector decomposition~\cite{sector} with a private version
of \texttt{pySecDec}~\cite{pySecDec,pySecDec2}.
At four loops we reproduce the analytic poles through $\eps^{-4}$
of Ref.~\cite{BernFour} and all eight numerical double-pole Mellin
projections of Ref.~\cite{CSV} within the quoted uncertainties.

Besides the ladders $I_a$ and $I_1$, we computed the seven
four-loop integrals $I_b,I_c,I_d,I_e,I_f,I_{d_2},I_{f_2}$ through
$\eps^0$ and the 33 five-loop integrals $I_2,\ldots,I_{34}$
through $\eps^{-2}$. The off-shell magic identities relating
$I_a,\ldots,I_e$ in four dimensions~\cite{Magic,OffShell,Correlator}
do not survive dimensional regularization on shell. Even at $s=t$
their $\eps^{-6}$ coefficients are distinct~\cite{BernFour}.
We therefore evaluated all integrals independently.

Cesinger \emph{et al.}~\cite{boxes} computed the one-loop box
$B_1$ and the two- through five-loop ladders $B_2,B_3,I_a,I_1$
through weight ten. We restored the common scale before crossing
and verified that our independent results agree with theirs
through weight eight for all five integrals. For $I_a$ see also
Refs.~\cite{Bargiela,Brunello}.

For the three-loop tennis court $J$, our independent evaluation
reproduces the result of Bern, Dixon, and Smirnov through
$\eps^0$ [Eqs.~(B9) and (B10) of Ref.~\cite{BDS}]. Henn,
Smirnov, and Smirnov~\cite{HSS} confirmed this weight-six
result. We solved their differential equations for family~E
to check the coefficients of $\eps$ and $\eps^2$.

\section{Analysis}

\paragraph*{The five-loop cusp.---}
Each of the five functions $W_\ell$ has uniform weight eight.
This property emerges in the sum over integrals. For example,
$[I_{34}]_{-4}=5\zeta_5$ has weight five, one less than expected.
Lower-weight terms and rational prefactors depending on $x$
cancel in the amplitude.

The coefficient of the double pole
in $M_5$ contains 246 distinct nonempty words. We insert the five
functions $W_\ell$ and their scale derivatives into Eq.~\eqref{eq:logfive}
and expand products using the shuffle identity. All 246 words
cancel at the double pole, as do all powers of $X$ and $Y$.
We obtain
\begin{equation}
 L_5=-\frac{1}{\eps^2}\!
  \left(\frac{7096}{4375}\zeta_2^4+\frac4{25}\zeta_2\zeta_3^2
          +\frac45\zeta_3\zeta_5\right)+O(\eps^{-1}).
 \label{eq:L5}
\end{equation}
All poles from $\eps^{-10}$ through $\eps^{-3}$ vanish.
The cancellation of the $x$ dependence is independent of scale
homogeneity, which constrains only the common scale.
Multiplication by $-50$ gives Eq.~\eqref{eq:result}, confirming
the five-loop prediction of the BES equation~\cite{BES} term by
term. Omitting the dressing phase would reverse the signs of
both $\zeta_2\zeta_3^2$ and $\zeta_3\zeta_5$~\cite{ES,BES}.

\paragraph*{The four-loop BDS test.---}
At four loops we can test the BDS iteration through the finite
part. For general Euclidean kinematics we form
\begin{equation}
 L_4=M_4-M_1M_3-\tfrac12 M_2^2+M_1^2M_2-\tfrac14 M_1^4 .
 \label{eq:logfour}
\end{equation}
The finite part of $M_4$ also contains 246 distinct nonempty words
in our basis. After shuffle multiplication they all cancel, leaving
\begin{equation}
 [L_4]_0=f_0^{(4)}(4\zeta_2-XY)+\tfrac14 f_1^{(4)}(X+Y)+K_4 .
 \label{eq:finitefour}
\end{equation}
Since $[M_1]_0=4\zeta_2-XY$, combining this result with the poles gives
\begin{equation}
 L_4=(f_0^{(4)}+\eps f_1^{(4)})M_1(4\eps)
       +K_4+O(\eps).
 \label{eq:bds}
\end{equation}
This verifies Eq.~(2.25) of Ref.~\cite{BernFour} in logarithmic
form for arbitrary $s/t$. In particular, the entire kinematic
dependence through the finite part is inherited from one loop.
The pole coefficients reproduce the known cusp and collinear
anomalous dimensions~\cite{HKM,Dixon,Lee},
\begin{align}
 f_0^{(4)}&=-\tfrac{219}{8}\zeta_6-\zeta_3^2, \notag\\
 f_1^{(4)}&=-\tfrac{75}{2}\zeta_7-32\zeta_2\zeta_5-48\zeta_3\zeta_4 .
 \label{eq:f}
\end{align}
We obtain the four-point constant
\begin{equation}
 K_4=-\tfrac{40819}{84000}\zeta_2^4+\tfrac{65}{8}\zeta_2\zeta_3^2
          +13\zeta_3\zeta_5+\tfrac35\zft .
 \label{eq:K}
\end{equation}
Four-point scattering fixes only the combination
$K_4=C^{(4)}-f_2^{(4)}/8$~\cite{Dixon,SAGEX,BassoBDS} because the term
$\eps^2 f_2^{(4)}$ in the BDS iteration multiplies
$M_1(4\eps)=-1/(8\eps^2)+O(\eps^{-1})$.

Converting from $a$ to $g^2$, we find that $16K_4$ agrees
exactly with Basso's prediction for $c_4^{(4)}$ in Eq.~(22)
of Ref.~\cite{BassoBDS}. In Sec.~IV of that paper, Basso
reports an unpublished calculation communicated to him by
Michael Ruf. It yields the same four-point constant by evaluating
all eight planar four-loop integrals through their finite parts
using differential equations.

\paragraph*{Cancellation of \texorpdfstring{$\zft$}{zeta(5,3)}.---}
It is interesting to closely follow the cancellation of 
the multiple zeta value $\zft=\sum_{n>m>0}n^{-5}m^{-3}$ in the final expression for $\cusp$. Denote its
coefficient in the constant term of $W_\ell$ in our basis by
$d_\ell$. We find
\begin{equation}
 45(d_\ell)_{\ell=1}^5=(0,-3672,6599,-5827,3352).
 \label{eq:d}
\end{equation}
Products of lower weights do not generate $\zft$ in this basis.
At fixed $u=a/\eps^2$ the leading term of $\M$ is $e^{-2u}$
through $u^5$. Thus the coefficient of $\eps^8\zft$ in
$\log\M$ is $e^{2u}\sum_{\ell=1}^5d_\ell u^\ell$ through $u^5$.
At consecutive orders this gives
\begin{align}
 d_4+2d_3+2d_2&=\tfrac35,\notag\\
 d_5+2d_4+2d_3+\tfrac43 d_2&=0 .
 \label{eq:depth}
\end{align}
Thus the depth-two period in the finite four-loop logarithm is
essential to its absence from the five-loop cusp.

\paragraph*{The four-loop hard function.---}
To isolate the angular
dependence, divide $\M$ by the two tree-normalized Sudakov form
factors $F$ in the same scheme~\cite{wedge},
\begin{equation}
 H_4(x)=\lim_{\eps\to0}\frac{\M(S,T;\eps)}
 {F(S;\eps)F(T;\eps)} .
\end{equation}
The conformal Ward identity fixes the dependence on $x$ up to
a constant~\cite{Ward}. We write $[a^n]f(a)$ for the coefficient
of $a^n$ in the expansion of $f(a)$ about $a=0$ and use the same
notation for monomials in several variables.
Using the finite form factor of
Ref.~\cite{Lee}, we find
\begin{align}
 [a^4]\log H_4(x)={}&\tfrac12 f_0^{(4)}\log^2 x
                -\tfrac{6081}{140}\zeta_2^4 \notag\\
                &-\zeta_2\zeta_3^2-10\zeta_3\zeta_5 .
 \label{eq:hard}
\end{align}
Each $\log F$ contributes $3\zft/10$ at this order, accounting
for the entire depth-two term of Eq.~\eqref{eq:K}. As Basso
observed [Sec.~VII of Ref.~\cite{BassoBDS}], his conjectured
BDS constants involve only products of single zeta values.
In his prediction both $\zft$ terms arise from $f_2^{(4)}$
and thus cancel in $\log H_4$.

For the tilted BES kernel $K(\theta)$ of Basso, Dixon, and
Papathanasiou~\cite{BDP}, let $D(\theta)=\log\det[1+K(\theta)]$.
In our normalization, Basso's conjectures predict the all-order
relation [Eqs.~(C2) and (C9) of Ref.~\cite{BassoBDS}]
\begin{equation}
 \log H_4(1)=D(\pi/4)+D(0).
 \label{eq:det}
\end{equation}
Here $K(\pi/4)$ is the ordinary BES kernel. The null octagon
result of Belitsky and Korchemsky~\cite{BK} gives
$D(0)=\tfrac14\log[\sinh(4\pi g)/(4\pi g)]$ in the conventions
of Ref.~\cite{BDP}. We independently identified this determinant
sum in our result, which verifies Eq.~\eqref{eq:det} through
four loops. As shown in
\hyperref[sec:sudakov]{Sec.~3} of the Supplemental Material,
this tests the combination $C_A-2C_F$ of Basso's two BDS constants.

Georgoudis~\cite{Georgoudis} proposed a hard function $H_{\rm LS}$
for the squared structure constant of a large-spin twist-two
operator and two half-BPS operators. In his Eq.~(8) the same
determinant sum enters $\log H_{\rm LS}$ with coefficient $-2$.
Combining the two proposals thus gives
\begin{equation*}
 \log H_4(1)+\tfrac12\log H_{\rm LS}
 =2\Gamma_{\rm third}-\tfrac{\pi^2}{4}\cusp .
\end{equation*}
For the scalar flux-tube measure $\mu_\phi$, $\Gamma_{\rm third}$
is the constant term in the large-rapidity expansion of
$\log[\mu_\phi(u)/\mu_\phi^{\rm LO}(u)]$ in powers of
$\log u+\gamma_E$~\cite{BDT}.

\section{Outlook}

Our next target is the finite part of the five-loop amplitude. The methods that allowed
us to carry out the integrals reported here make this extension
appear feasible. Extending the lower-loop inputs by two
orders in $\eps$ would then allow a test of BDS iteration at
weight ten. An independent calculation of the finite five-loop
Sudakov form factor would then let us test the next coefficient of Eq.~\eqref{eq:det}.

\section*{Acknowledgments}

I am especially grateful to Johannes Henn for suggesting the calculation of the
five-loop cusp anomalous dimension as a natural application of
tropical geometry. I thank Sebastian Mizera and Mathieu
Giroux for our discussions and collaborations on tropical
subtraction methods.

I acknowledge the extensive use of ChatGPT-6.3 Astra and Claude Opus~5.5
for assistance with coding, computations, checks and manuscript editing. I take full responsibility for the scientific content.

Funded by the European Union (ERC, UNIVERSE PLUS, 101118787).
Views and opinions expressed are however those of the author only
and do not necessarily reflect those of the European Union or the
European Research Council Executive Agency. Neither the European
Union nor the granting authority can be held responsible for them.

\section*{Data Availability}

The analytic results supporting this Letter are publicly available
in the ancillary file \texttt{PlanarN4SYM.zip}. 

\newcommand{\paper}[2]{\href{https://arxiv.org/abs/#1}{#2}}

\onecolumngrid
\clearpage
\setcounter{equation}{0}
\linespread{0.97}\selectfont
\setlength{\abovedisplayskip}{6pt plus 2pt minus 2pt}
\setlength{\belowdisplayskip}{6pt plus 2pt minus 2pt}

\renewcommand{\theequation}{S\arabic{equation}}
\renewcommand{\theHequation}{supp.\arabic{equation}}
\begin{center}
\large\bfseries Supplemental Material\\[4pt]
The Five-Loop Cusp Anomalous Dimension\\
in Planar $\SYM$ Super Yang--Mills Theory
\end{center}

\section*{1. Amplitudes and channel sums}
With $F^\times(S,T)=F(T,S)$, the ladders $B_\ell$ and tennis court $J$ give~\cite{GSB,BRY,ABDK,BDS}
\begin{equation}
 M_1=-\tfrac12 B_1,\qquad
 M_2=\tfrac14(B_2+B_2^\times),\qquad
 M_3=-\tfrac18(B_3+B_3^\times+2J+2J^\times).
\end{equation}
The directory \texttt{lower\_loop/} in the expanded data set gives our independent results through weight eight.
For $\ell=1,2,3$ we reproduce $B_\ell=S^{-\ell\eps}\mathcal B^{(\ell)}(S/T)$ from \texttt{planar\_boxes.m} of Ref.~\cite{boxes}.
In the notation of Sec.~2, $J$ has propagators $(57,25,35,36,46,67,56,17,27,47)$ and numerator $s^2t\,x_{37}^2$.
We find $8\eps^6 T^{3\eps}J=f^E_{39}(S/T,\eps)+O(\eps^9)$, with $[J]_{-6}=16/9$.
We checked $J$ through $\eps^0$ against Ref.~\cite{BDS} and the next two orders using the family~E equations of Ref.~\cite{HSS}.

At four and five loops we include the relative signs in the numerators. With $\hat I_j=I_j(S,T)+I_j(T,S)$, we obtain~\cite{BernFour,BCJK}
\begin{align}
 M_4&=\tfrac{1}{16}\big[\hat I_a+2\hat I_b+2\hat I_c+\hat I_d
      +4\hat I_e+2\hat I_f+2\hat I_{d_2}+I_{f_2}\big],\label{eq:sumfour}\\
 M_5&=-\tfrac{1}{32}\big[\hat I_1+2\hat I_2+2\hat I_3+2\hat I_4
      +\hat I_5+\hat I_6+2\hat I_7+4\hat I_8+2\hat I_9
      +4\hat I_{10}+2\hat I_{11}+4\hat I_{12}\notag\\
    &\hphantom{{}=-\tfrac{1}{32}\big[}{}+4\hat I_{13}+4\hat I_{14}+4\hat I_{15}
      +2\hat I_{16}+4\hat I_{17}+4\hat I_{18}+4\hat I_{19}
      +4\hat I_{20}+2\hat I_{21}+I_{22}+2\hat I_{23}\notag\\
    &\hphantom{{}=-\tfrac{1}{32}\big[}{}+4\hat I_{24}+4\hat I_{25}+4\hat I_{26}
      +2\hat I_{27}+4\hat I_{28}+4\hat I_{29}+4\hat I_{30}
      +2\hat I_{31}+\hat I_{32}+4\hat I_{33}+2\hat I_{34}\big].
      \label{eq:sumfive}
\end{align}
The crossing-symmetric $I_{f_2}$ and $I_{22}$ occur once.
We adapted the ancillary expressions for $I_a=B_4^\times$ and $I_1=B_5$ from Ref.~\cite{boxes}.
In the expanded data set, \texttt{d2.m} and \texttt{f2.m} give $-I_{d_2}$ and $-I_{f_2}$.
Their direct and crossed weights $(-2,-2)$ and $(-1,0)$ absorb the minus signs in Fig.~\ref{fig:fourloops}.

To check Eq.~\eqref{eq:sumfive} in $D$ dimensions, we project Eq.~(2) of Ref.~\cite{BCJR} onto $N_c^5\operatorname{Tr}(1234)$.
Of 416 cubic graphs, 18 contribute. We expand scalar products in inverse propagators and cancel common factors,
treating the 32 nonzero squared distances as formal variables. With external labels fixed, we find
2101 Laurent monomials up to permutations of $x_5,\ldots,x_9$. After summation, 119, 24, 46 and 4 survive
with 16, 15, 14 and 13 propagators, respectively. Before the common factor $-1/32$,
124 coefficients are $+1$ and 69 are $-1$. For instance, graphs 110 and 309 contribute $+1$ and $-2$
to each orientation of $I_{26}$.

\section*{2. Four- and five-loop integrals}
Let $E_j$ be the set of pairs $ab$ of regions sharing an internal line in graph $j$.
Figures~\ref{fig:fourloops}--\ref{fig:quartic} show the signed numerator $N_j$ to the left of each graph.
In terms of dimensionful dual momenta, Eqs.~\eqref{eq:sumfour} and~\eqref{eq:sumfive} use the $\ell$-loop integrals
\begin{equation}
 I_j(S,T)=\left(\frac{-\ii\,e^{\gamma_E\eps}(\mu^2)^\eps}{\pi^{D/2}}\right)^{\!\ell}
 \int\!\left(\prod_{r=5}^{4+\ell}\dd^D x_r\right)
 \frac{N_j}{\prod_{ab\in E_j}(x_{ab}^2+\ii 0)},\qquad
 x_{ab}^2=(x_a-x_b)^2,\qquad D=4-2\eps .
 \label{eq:integral}
\end{equation}
The ancillary files set $\mu^2=1$ and write $q_{ab}=x_{ab}^2$.
Exterior regions $1,2,3,4$ run clockwise from the left, with lightlike adjacent separations,
$s=x_{24}^2=-\mu^2 S$ and $t=x_{13}^2=-\mu^2 T$. Dots give the indices of $x_{ab}^2$.
\begingroup
\setcounter{figure}{0}
\renewcommand{\thefigure}{S\arabic{figure}}
\renewcommand{\theHfigure}{supp.\arabic{figure}}
\newcommand{\regionmark}[3]{%
  \fill ({#2+1.65},{#3+1.35}) circle[radius=1.12pt];
  \node[font=\scriptsize] at ({#2-1.45},{#3-1.0}) {$#1$};}
\newcommand{\leglabels}{%
  \node[anchor=east,font=\scriptsize] at (-8,\gh+7) {$k_1$};
  \node[anchor=east,font=\scriptsize] at (-8,-7) {$k_2$};
  \node[anchor=west,font=\scriptsize] at (\gw+8,-7) {$k_3$};
  \node[anchor=west,font=\scriptsize] at (\gw+8,\gh+7) {$k_4$};}
\newcommand{\loopgraph}[7][7]{%
  \begin{tikzpicture}[x=1pt,y=-1pt,baseline=(axis),inner sep=0pt,outer sep=0pt,
      line cap=round,line join=round,line width=.68pt,font=\small]
    \def\gw{#4}\def\gh{#5}
    \coordinate (axis) at (0,{#5/2});
    \draw (0,0) rectangle (#4,#5)
      (0,0)--++(-6.6,-6.6) (#4,0)--++(6.6,-6.6)
      (0,#5)--++(-6.6,6.6) (#4,#5)--++(6.6,6.6);
    \draw #6;
    #7
    \node[anchor=east] at (-#1,{#5/2}) {$#3$};
    \node at ({#4/2},{#5+15.6}) {$(#2)$};
    \pgfresetboundingbox
    \path[use as bounding box] ({#4/2-\leftspan},-\topspan)
      rectangle ({#4/2+\rightspan},{#5+20.5});
  \end{tikzpicture}}
\newcommand{\graphcolumns}[2]{\def\leftspan{#1}\def\rightspan{#2}}
\newcommand{\topspan}{10}
\newcommand{\graphrow}[1]{\par\nointerlineskip\hbox to \linewidth{\hfil#1\hfil}}
\newcommand{\graphstart}[1]{\par\refstepcounter{figure}\label{#1}}
\newcommand{\graphcaption}[1]{%
  \par\vspace{5.5pt}{\small\noindent FIG.~\thefigure. #1\par}}

\graphstart{fig:fourloops}
\graphcolumns{76}{50}
\par\vskip 9pt
\graphrow{%
  \loopgraph{I_{a}}{s^4t}{66}{20}%
    {(16.5,20)--(16.5,0) (33,20)--(33,0) (49.5,20)--(49.5,0)}%
    {\leglabels}\hfil%
  \loopgraph{I_{b}}{st^2x_{48}^4}{52.5}{35}%
    {(0,17.5)--(52.5,17.5) (17.5,35)--(17.5,17.5) (35,35)--(35,17.5)}%
    {\regionmark{4}{26.25}{41}\regionmark{8}{26.25}{8.75}}\hfil%
  \loopgraph{I_{c}}{s^3tx_{36}^2}{52.5}{35}%
    {(17.5,35)--(17.5,0) (35,35)--(35,0) (35,17.5)--(52.5,17.5)}%
    {\regionmark{3}{60}{17.5}\regionmark{6}{26.25}{17.5}}\hfil%
  \loopgraph{I_{d}}{s^3tx_{58}^2}{52.5}{35}%
    {(17.5,35)--(17.5,0) (35,35)--(35,0) (17.5,17.5)--(35,17.5)}%
    {\regionmark{5}{8.75}{17.5}\regionmark{8}{43.75}{17.5}}%
}
\vskip 9pt
\graphrow{%
  \loopgraph{I_{e}}{s^2tx_{28}^2x_{35}^2}{52.5}{35}%
    {(17.5,35)--(17.5,0) (17.5,17.5)--(52.5,17.5) (35,17.5)--(35,0)}%
    {\regionmark{2}{26.25}{-6.3}\regionmark{3}{60}{17.5}\regionmark{5}{8.75}{17.5}\regionmark{8}{35}{26.25}}\hfil%
  \loopgraph[16]{I_{f}}{s^2tx_{16}^2x_{38}^2}{36}{39.6}%
    {(18,39.6)--(18,0) (0,16.92)--(18,16.92) (18,22.68)--(36,22.68)}%
    {\regionmark{1}{-7.5}{19.8}\regionmark{3}{43.5}{19.8}\regionmark{6}{27}{11.34}\regionmark{8}{9}{28.26}}\hfil%
  \loopgraph{I_{d_2}}{-s^2t}{52.5}{35}%
    {(0,35)--(26.25,0) (26.25,35)--(52.5,0) (13.125,17.5)--(39.375,17.5)}%
    {}\hfil%
  \loopgraph{I_{f_2}}{-s^2t^2}{36}{36}%
    {(0,18)--(36,18) (18,36)--(18,0)}%
    {}%
}
\graphcaption{Four-loop integrals of Ref.~\cite{BernFour} with the factor $st$ included.
For $I_f$ we use the numerator of Eq.~(4.2) of that reference.}

\clearpage
\graphstart{fig:cubic}
\graphcolumns{101}{67}
\graphrow{%
  \loopgraph[10]{I_{1}}{st^5}{18}{90}%
    {(0,18)--(18,18) (0,36)--(18,36) (0,54)--(18,54) (0,72)--(18,72)}%
    {\leglabels}\hfil%
  \loopgraph{I_{2}}{st^4x_{47}^2}{36}{72}%
    {(0,18)--(36,18) (0,36)--(36,36) (0,54)--(36,54) (18,54)--(18,72)}%
    {\regionmark{4}{18}{78}\regionmark{7}{18}{45}}\hfil%
  \loopgraph{I_{3}}{st^4x_{69}^2}{36}{72}%
    {(0,18)--(36,18) (0,36)--(36,36) (0,54)--(36,54) (18,36)--(18,54)}%
    {\regionmark{6}{18}{27}\regionmark{9}{18}{63}}%
}
\vskip 17pt
\graphrow{%
  \loopgraph{I_{4}}{st^3x_{46}^4}{54}{54}%
    {(0,18)--(54,18) (0,36)--(54,36) (18,36)--(18,54) (36,36)--(36,54)}%
    {\regionmark{4}{27}{60}\regionmark{6}{27}{27}}\hfil%
  \loopgraph{I_{5}}{st^3x_{59}^4}{54}{54}%
    {(0,18)--(54,18) (0,36)--(54,36) (18,18)--(18,36) (36,18)--(36,36)}%
    {\regionmark{5}{27}{9}\regionmark{9}{27}{45}}\hfil%
  \loopgraph{I_{6}}{st^3x_{27}^2x_{47}^2}{36}{54}%
    {(0,18)--(36,18) (0,36)--(36,36) (18,0)--(18,18) (18,36)--(18,54)}%
    {\regionmark{2}{18}{-6.3}\regionmark{4}{18}{60}\regionmark{7}{18}{27}}%
}
\vskip 17pt
\graphcolumns{83}{43}
\graphrow{%
  \loopgraph{I_{7}}{s^2tx_{35}^6}{32}{64}%
    {(16,0)--(16,64) (16,16)--(32,16) (16,32)--(32,32) (16,48)--(32,48)}%
    {\regionmark{3}{39.5}{32}\regionmark{5}{8}{32}}\hfil%
  \loopgraph{I_{8}}{st^2x_{45}^2x_{36}^4}{32}{64}%
    {(0,16)--(32,16) (16,16)--(16,64) (16,32)--(32,32) (16,48)--(32,48)}%
    {\regionmark{3}{39.5}{32}\regionmark{4}{16}{70}\regionmark{5}{16}{8}\regionmark{6}{8}{40}}\hfil%
  \loopgraph{I_{9}}{st^3x_{59}^2x_{36}^2}{32}{64}%
    {(0,16)--(32,16) (0,48)--(32,48) (16,16)--(16,48) (16,32)--(32,32)}%
    {\regionmark{3}{39.5}{32}\regionmark{5}{16}{8}\regionmark{6}{8}{32}\regionmark{9}{16}{56}}\hfil%
  \loopgraph{I_{10}}{st^3x_{46}^2x_{37}^2}{32}{64}%
    {(0,16)--(32,16) (0,32)--(32,32) (16,32)--(16,64) (16,48)--(32,48)}%
    {\regionmark{3}{39.5}{32}\regionmark{4}{16}{70}\regionmark{6}{16}{24}\regionmark{7}{8}{48}}%
}
\vskip 17pt
\graphrow{%
  \loopgraph[16]{I_{11}}{s^2tx_{35}^2x_{17}^2x_{38}^2}{32}{64}%
    {(16,0)--(16,64) (0,32)--(16,32) (16,16)--(32,16) (16,48)--(32,48)}%
    {\regionmark{1}{-7.5}{32}\regionmark{3}{39.5}{32}\regionmark{5}{8}{16}\regionmark{7}{24}{32}\regionmark{8}{8}{48}}\hfil%
  \loopgraph{I_{12}}{st^2x_{35}^2x_{28}^2x_{47}^2}{32}{64}%
    {(16,0)--(16,64) (0,32)--(16,32) (16,16)--(32,16) (16,48)--(32,48)}%
    {\regionmark{2}{16}{-6.3}\regionmark{3}{39.5}{32}\regionmark{4}{16}{70}\regionmark{5}{8}{16}\regionmark{7}{24}{32}\regionmark{8}{8}{48}}\hfil%
  \loopgraph{I_{13}}{st^2x_{27}^2x_{37}^2x_{46}^2}{32}{64}%
    {(16,0)--(16,64) (0,16)--(16,16) (16,32)--(32,32) (16,48)--(32,48)}%
    {\regionmark{2}{16}{-6.3}\regionmark{3}{39.5}{32}\regionmark{4}{16}{70}\regionmark{6}{24}{16}\regionmark{7}{8}{40}}\hfil%
  \loopgraph[16]{I_{14}}{s^2tx_{16}^2x_{37}^4}{32}{64}%
    {(16,0)--(16,64) (0,16)--(16,16) (16,32)--(32,32) (16,48)--(32,48)}%
    {\regionmark{1}{-7.5}{32}\regionmark{3}{39.5}{32}\regionmark{6}{24}{16}\regionmark{7}{8}{40}}%
}
\vskip 17pt
\graphrow{%
  \loopgraph{I_{15}}{s^2tx_{35}^4x_{47}^2}{48}{48}%
    {(16,0)--(16,48) (32,32)--(32,48) (16,16)--(48,16) (16,32)--(48,32)}%
    {\regionmark{3}{55.5}{24}\regionmark{4}{24}{54}\regionmark{5}{8}{24}\regionmark{7}{32}{24}}\hfil%
  \loopgraph{I_{16}}{s^2tx_{35}^4x_{69}^2}{48}{48}%
    {(16,0)--(16,48) (32,16)--(32,32) (16,16)--(48,16) (16,32)--(48,32)}%
    {\regionmark{3}{55.5}{24}\regionmark{5}{8}{24}\regionmark{6}{32}{8}\regionmark{9}{32}{40}}\hfil%
  \loopgraph{I_{17}}{s^2tx_{35}^2x_{46}^2x_{29}^2}{48}{48}%
    {(16,0)--(16,48) (32,0)--(32,48) (16,32)--(32,32) (32,16)--(48,16)}%
    {\regionmark{2}{24}{-6.3}\regionmark{3}{55.5}{24}\regionmark{4}{24}{54}\regionmark{5}{8}{24}\regionmark{6}{24}{16}\regionmark{9}{40}{32}}\hfil%
  \loopgraph{I_{18}}{s^3tx_{59}^2x_{36}^2}{48}{48}%
    {(16,0)--(16,48) (32,0)--(32,48) (16,32)--(32,32) (32,16)--(48,16)}%
    {\regionmark{3}{55.5}{24}\regionmark{5}{8}{24}\regionmark{6}{24}{16}\regionmark{9}{40}{32}}%
}
\vskip 17pt
\graphrow{%
  \loopgraph{I_{19}}{s^2tx_{35}^2x_{46}^2x_{37}^2}{48}{48}%
    {(16,0)--(16,48) (16,16)--(48,16) (32,16)--(32,48) (32,32)--(48,32)}%
    {\regionmark{3}{55.5}{24}\regionmark{4}{24}{54}\regionmark{5}{8}{24}\regionmark{6}{32}{8}\regionmark{7}{24}{32}}\hfil%
  \loopgraph{I_{20}}{s^2tx_{35}^2x_{46}^2x_{59}^2}{48}{48}%
    {(16,0)--(16,48) (16,16)--(48,16) (32,16)--(32,48) (16,32)--(32,32)}%
    {\regionmark{3}{55.5}{24}\regionmark{4}{24}{54}\regionmark{5}{8}{24}\regionmark{6}{32}{8}\regionmark{9}{40}{32}}\hfil%
  \loopgraph{I_{21}}{st^2x_{28}^2x_{46}^2x_{59}^2}{48}{48}%
    {(12,24)--(24,12) (24,12)--(36,24) (36,24)--(24,36) (24,36)--(12,24) (24,0)--(24,12) (24,36)--(24,48) (0,24)--(12,24) (36,24)--(48,24)}%
    {\regionmark{2}{24}{-6.3}\regionmark{4}{24}{54}\regionmark{5}{9.6}{9.6}\regionmark{6}{38.4}{9.6}\regionmark{8}{9.6}{38.4}\regionmark{9}{38.4}{38.4}}\hfil%
  \loopgraph{I_{22}}{-s^2t^2x_{59}^2x_{68}^2}{48}{48}%
    {(12,24)--(24,12) (24,12)--(36,24) (36,24)--(24,36) (24,36)--(12,24) (24,0)--(24,12) (24,36)--(24,48) (0,24)--(12,24) (36,24)--(48,24)}%
    {\regionmark{5}{9.6}{9.6}\regionmark{6}{38.4}{9.6}\regionmark{8}{9.6}{38.4}\regionmark{9}{38.4}{38.4}}%
}
\graphcaption{Five-loop integrals with cubic vertices only (Fig.~7 of Ref.~\cite{BCJK}).
Equation~\eqref{eq:sumfive} gives the multiplicities and the common factor $-1/32$ for this figure and Fig.~\ref{fig:quartic}.}

\clearpage
\graphstart{fig:quartic}
\graphcolumns{76}{50}
\graphrow{%
  \loopgraph[10]{I_{23}}{-st^3x_{45}^2}{30}{38}%
    {(0,12.6667)--(30,12.6667) (0,25.3333)--(30,25.3333) (15,12.6667)--(15,38)}%
    {\leglabels\regionmark{4}{15}{44}\regionmark{5}{15}{6.3333}}\hfil%
  \loopgraph{I_{24}}{-s^2t^2x_{35}^2}{30}{38}%
    {(15,0)--(15,38) (0,25.3333)--(30,25.3333) (15,12.6667)--(30,12.6667)}%
    {\regionmark{3}{37.5}{19}\regionmark{5}{7.5}{12.6667}}\hfil%
  \loopgraph{I_{25}}{-st^3}{30}{38}%
    {(0,12.6667)--(30,12.6667) (0,25.3333)--(30,12.6667) (0,38)--(30,25.3333) (15,19)--(15,31.6667)}%
    {}\hfil%
  \loopgraph{I_{26}}{-st^2x_{45}^2}{30}{38}%
    {(0,12.6667)--(30,12.6667) (0,38)--(15,12.6667) (15,38)--(30,12.6667) (7.5,25.3333)--(22.5,25.3333)}%
    {\regionmark{4}{15}{44}\regionmark{5}{15}{6.3333}}%
}
\vskip 7pt
\graphrow{%
  \loopgraph{I_{27}}{-s^2tx_{59}^2}{36}{38}%
    {(0,38)--(18,0) (18,38)--(36,0) (12,12.6667)--(30,12.6667) (6,25.3333)--(24,25.3333)}%
    {\regionmark{5}{5.94}{8.512}\regionmark{9}{30.06}{29.488}}\hfil%
  \loopgraph{I_{28}}{-st^2x_{36}^2}{30}{38}%
    {(0,12.6667)--(30,0) (0,38)--(30,25.3333) (15,6.3333)--(15,31.6667) (15,19)--(30,12.6667)}%
    {\regionmark{3}{37.5}{19}\regionmark{6}{7.5}{22.1667}}\hfil%
  \loopgraph{I_{29}}{-s^2tx_{37}^2}{36}{38}%
    {(0,38)--(18,0) (18,38)--(36,0) (12,12.6667)--(30,12.6667) (24,25.3333)--(36,25.3333)}%
    {\regionmark{3}{43.5}{19}\regionmark{7}{15.12}{25.232}}\hfil%
  \loopgraph{I_{30}}{-st^2x_{35}^2x_{27}^2}{30}{38}%
    {(15,0)--(15,25.3333) (15,12.6667)--(30,12.6667) (15,25.3333)--(30,25.3333) (0,19)--(15,19) (0,38)--(15,25.3333)}%
    {\regionmark{2}{15}{-6.3}\regionmark{3}{37.5}{19}\regionmark{5}{7.5}{9.5}\regionmark{7}{22.5}{19}}%
}
\vskip 7pt
\graphrow{%
  \loopgraph{I_{31}}{-st^2x_{46}^2x_{29}^2}{38}{38}%
    {(0,19)--(12.6667,9.5) (12.6667,9.5)--(25.3333,19) (25.3333,19)--(12.6667,28.5) (12.6667,28.5)--(0,19) (12.6667,0)--(12.6667,9.5) (12.6667,28.5)--(12.6667,38) (25.3333,19)--(38,19)}%
    {\regionmark{2}{19}{-6.3}\regionmark{4}{19}{44}\regionmark{6}{26.6}{8.075}\regionmark{9}{26.6}{29.925}}\hfil%
  \loopgraph{I_{32}}{s^2t^2}{22}{38}%
    {(0,19)--(11,9.5) (11,9.5)--(22,19) (22,19)--(11,28.5) (11,28.5)--(0,19) (11,0)--(11,9.5) (11,28.5)--(11,38)}%
    {}\hfil%
  \loopgraph[16]{I_{33}}{-s^2tx_{16}^2}{38}{38}%
    {(0,19)--(12.6667,9.5) (12.6667,9.5)--(25.3333,19) (25.3333,19)--(12.6667,28.5) (12.6667,28.5)--(0,19) (12.6667,0)--(12.6667,9.5) (12.6667,28.5)--(12.6667,38) (25.3333,19)--(38,38)}%
    {\regionmark{1}{-7.5}{19}\regionmark{6}{26.6}{8.075}}\hfil%
  \loopgraph{I_{34}}{st^2}{38}{38}%
    {(0,19)--(11.0833,10.6875) (11.0833,10.6875)--(22.1667,19) (22.1667,19)--(11.0833,27.3125) (11.0833,27.3125)--(0,19) (11.0833,10.6875)--(38,0) (11.0833,27.3125)--(38,38) (22.1667,19)--(38,19)}%
    {}%
}
\graphcaption{Five-loop integrals with both cubic and quartic vertices (Fig.~8 of Ref.~\cite{BCJK}).}
\endgroup

\linespread{0.94}\selectfont
\setlength{\abovedisplayshortskip}{3pt plus 1pt minus 1pt}
\setlength{\belowdisplayshortskip}{3pt plus 1pt minus 1pt}
\setlength{\abovedisplayskip}{4pt plus 1pt minus 1pt}
\setlength{\belowdisplayskip}{4pt plus 1pt minus 1pt}
\section*{3. Sudakov subtraction and the determinant comparison}
\label{sec:sudakov}
At unit scale Eq.~(4.12) of Ref.~\cite{Lee} gives, after converting the coupling to $a=2g^2$,
\begin{equation}
 [a^4\eps^0]\log F(1;\eps)=\frac1{16}\left(\frac{24}{5}\zft+
 184\zeta_3\zeta_5+41\zeta_2\zeta_3^2+\frac{1505381}{10500}\zeta_2^4\right).
\end{equation}
At $S=T=1$ we subtract twice this expression from $4\zeta_2 f_0^{(4)}+K_4$.
For general $S,T$ the factors $S^{-4\eps}$ and $T^{-4\eps}$ in $\log F$
cancel the term linear in $X+Y$ in Eq.~\eqref{eq:finitefour} and leave
$f_0^{(4)}(X-Y)^2/2$ as the angular dependence in Eq.~\eqref{eq:hard}.

To compare conventions, let $C_A$ and $C_F$ denote the BDS constants for the amplitude
and the form factor in Ref.~\cite{BassoBDS}. At $S=T=1$ the one-loop finite parts
in units of $g^2$ are $8\zeta_2$ and $\zeta_2$, respectively. In the ratio defining
$H_4$ the infrared terms cancel, including the finite terms generated by the
$\eps^2$ coefficients of the BDS functions. Equations~(A1) and (C1) of
Ref.~\cite{BassoBDS} therefore give
\begin{equation}
 \log H_4(1)=C_A-2C_F+\tfrac32\zeta_2\cusp .
\end{equation}
Using Eqs.~\eqref{eq:f} and~\eqref{eq:hard} and $\cusp=\gamma_K/2$, we obtain
\begin{equation}
 [g^8](C_A-2C_F)=16[a^4]\log H_4(1)-48\zeta_2 f_0^{(4)}
 =-\frac{5755}{2}\zeta_8+32\zeta_2\zeta_3^2-160\zeta_3\zeta_5 .
\end{equation}
This agrees term by term with Table~I of Ref.~\cite{BassoBDS}. The four-gluon amplitude
and the Sudakov form factor alone cannot determine $C_A$ and $C_F$ separately.

Basso conjectures [Eqs.~(6) and (7) of Ref.~\cite{BassoBDS}]
\begin{equation}
 C_A=5D(\pi/4)-\tfrac52\zeta_2\cusp,\qquad
 C_F=2D(\pi/4)-\tfrac12 D(0)-\tfrac12\zeta_2\cusp .
\end{equation}
The explicit cusp terms cancel in $\log H_4(1)$, giving Eq.~\eqref{eq:det}.
Equivalently, Basso's Eq.~(C2) gives $\log\boldsymbol A_4=\log H_4(x)-D(0)$.
Restoring $D(0)$ in his Eq.~(C9) at $x=1$ yields the same prediction.

For the determinant at $\theta=\pi/4$ the matrix elements of Ref.~\cite{BDP} are
\begin{equation}
 K_{ij}=2j(-1)^{ij+j}\int_0^\infty
 \frac{\dd t}{t(e^t-1)}\,J_i(2gt)J_j(2gt),\qquad i,j\geq1 ,
\end{equation}
where $J_i$ denotes a Bessel function. In the expansion of $\operatorname{tr}\log(1+K)$
a cyclic product $K_{i_1i_2}\cdots K_{i_mi_1}$ starts at $g^{2\sum_k i_k}$. Hence
only the first four rows and columns are needed through four loops. Taylor expansion
of the Bessel functions reduces the integrals to $\Gamma(n)\zeta_n$.
Adding the octagon contribution $D(0)=-C(g)/4$ [Eq.~(1.8) of Ref.~\cite{BK}
and Eq.~(24) of Ref.~\cite{BDP}] gives
\begin{equation}
 D(\pi/4)+D(0)=3a\zeta_2-\frac{43}{4}a^2\zeta_4
 +a^3\left(\frac{435}{8}\zeta_6+\zeta_3^2\right)
 -a^4\left(\frac{6081}{140}\zeta_2^4+\zeta_2\zeta_3^2+10\zeta_3\zeta_5\right)
 +O(a^5).
\end{equation}
The lower orders agree with the corresponding subtraction using Eqs.~(4.9)--(4.11)
of Ref.~\cite{Lee}. Neither determinant enters the calculation of $\gamma_K^{(5)}$.

\section*{4. Techniques to restore linear reducibility}
\label{sec:linear}
One way to restore linear reducibility is to combine terms before
integrating by parts in parameter space~\cite{paramIBP}. For
$I_{28}$ and $I_{29}$ we write the two terms generated by the
numerator as a total divergence plus a remainder proportional to
$\eps$. We choose the vector field to be tangent to those
boundaries where linear reduction fails. This eliminates the
corresponding boundary terms while retaining the simpler ones.

A second approach is to change variables~\cite{PanzerVar}.
For the tennis court a change of variables \emph{before} subtraction
makes all 464 contributing integrals linearly reducible.
For $I_c$ we replace the triangle
$(\alpha_{67},\alpha_{68},\alpha_{78})$ by
$(uv,uw,vw)/(u+v+w)$ with $u,v,w>0$. Two inverse star--triangle
moves and a rescaling then expose a factor $\dd z/[z(1+z)]$
in both terms on the zero cone. Its regularized integral vanishes,
leaving only boundary contributions.

Changes of variables \emph{after} subtraction require care.
For instance, setting $z=c y$ in the last example and applying
$\Reg$ afresh in $y$ gives $-\log c$ instead of zero.
To preserve the prescription we attach independent Mellin powers
$\alpha_i^{\delta_i}$ to the original variables and transform them
with the integrand. The factor $c^\delta$ in
$z^\delta=c^\delta y^\delta$ then supplies the missing $\log c$
through a pole in $\delta$. We expand first in $\eps$ and take
Laurent constant terms in the $\delta_i$ in the prescribed order.

For $I_{34}$ we combine this prescription with star--triangle
transformations to reduce a three-loop subgraph to an effective
triangle. At $\eps=0$ dual conformal inversion fixes the dependence
on its three external points and reduces the normalization to the
four-spoke wheel period $20\zeta_5$~\cite{wheel}.


\begin{thebibliography}{99}
\makeatletter
\let\auto@bib@innerbib\@empty
\makeatother
\rightskip=0pt plus 2em
\bibitem{KM} G. P. Korchemsky and G. Marchesini,
Structure functions for large $x$ and renormalization of Wilson loops,
\paper{hep-ph/9210281}{Nucl. Phys. B \textbf{406}, 225 (1993)}.
\bibitem{BES} N. Beisert, B. Eden, and M. Staudacher,
Transcendentality and crossing,
\paper{hep-th/0610251}{J. Stat. Mech. (2007) P01021}.
\bibitem{ABDK} C. Anastasiou, Z. Bern, L. Dixon, and D. A. Kosower,
Planar amplitudes in maximally supersymmetric Yang--Mills theory,
\paper{hep-th/0309040}{Phys. Rev. Lett. \textbf{91}, 251602 (2003)}.
\bibitem{BDS} Z. Bern, L. J. Dixon, and V. A. Smirnov,
Iteration of planar amplitudes in maximally supersymmetric Yang--Mills
theory at three loops and beyond,
\paper{hep-th/0505205}{Phys. Rev. D \textbf{72}, 085001 (2005)}.
\bibitem{ES} B. Eden and M. Staudacher,
Integrability and transcendentality,
\paper{hep-th/0603157}{J. Stat. Mech. (2006) P11014}.
\bibitem{BernFour} Z. Bern, M. Czakon, L. J. Dixon, D. A. Kosower,
and V. A. Smirnov, The four-loop planar amplitude and cusp anomalous
dimension in maximally supersymmetric Yang--Mills theory,
\paper{hep-th/0610248}{Phys. Rev. D \textbf{75}, 085010 (2007)}.
\bibitem{obstruction} F. Cachazo, M. Spradlin, and A. Volovich,
Four-loop cusp anomalous dimension from obstructions,
\paper{hep-th/0612309}{Phys. Rev. D \textbf{75}, 105011 (2007)}.
\bibitem{HKM} J. M. Henn, G. P. Korchemsky, and B. Mistlberger,
The full four-loop cusp anomalous dimension in $\SYM$ super Yang--Mills and QCD,
\paper{1911.10174}{J. High Energy Phys. 04 (2020) 018}.
\bibitem{Huber} T. Huber, A. von Manteuffel, E. Panzer, R. M. Schabinger,
and G. Yang, The four-loop cusp anomalous dimension from the $\SYM$
Sudakov form factor,
\paper{1912.13459}{Phys. Lett. B \textbf{807}, 135543 (2020)}.
\bibitem{Lee} R. N. Lee, A. von Manteuffel, R. M. Schabinger,
A. V. Smirnov, V. A. Smirnov, and M. Steinhauser,
The four-loop $\SYM$ SYM Sudakov form factor,
\paper{2110.13166}{J. High Energy Phys. 01 (2022) 091}.
\bibitem{BCJK} Z. Bern, J. J. M. Carrasco, H. Johansson, and D. A. Kosower,
Maximally supersymmetric planar Yang--Mills amplitudes at five loops,
\paper{0705.1864}{Phys. Rev. D \textbf{76}, 125020 (2007)}.
\bibitem{Ward} J. M. Drummond, J. Henn, G. P. Korchemsky, and E. Sokatchev,
Conformal Ward identities for Wilson loops and a test of the duality
with gluon amplitudes,
\paper{0712.1223}{Nucl. Phys. B \textbf{826}, 337 (2010)}.
\bibitem{BassoBDS} B. Basso, Exact BDS constants in planar $\SYM$
super Yang--Mills theory, \arx{2612.44908}.
\bibitem{Higgs} J. M. Henn, S. G. Naculich, H. J. Schnitzer, and M. Spradlin,
More loops and legs in Higgs-regulated $\SYM$ SYM amplitudes,
\paper{1004.5381}{J. High Energy Phys. 08 (2010) 002}.
\bibitem{Regge} G. Falcioni, E. Gardi, C. Milloy, and L. Vernazza,
Climbing three-Reggeon ladders: Four-loop amplitudes in the high-energy
limit in full color,
\paper{2012.00613}{Phys. Rev. D \textbf{103}, L111501 (2021)}.
\bibitem{ReggeLong} G. Falcioni, E. Gardi, N. Maher, C. Milloy, and L. Vernazza,
Scattering amplitudes in the Regge limit and the soft anomalous dimension
through four loops,
\paper{2111.10664}{J. High Energy Phys. 03 (2022) 053}.
\bibitem{GSB} M. B. Green, J. H. Schwarz, and L. Brink,
$\SYM$ Yang--Mills and $\mathcal N=8$ supergravity as limits of string theories,
\href{https://doi.org/10.1016/0550-3213(82)90336-4}{Nucl. Phys. B \textbf{198}, 474 (1982)}.
\bibitem{BRY} Z. Bern, J. S. Rozowsky, and B. Yan,
Two-loop four-gluon amplitudes in $\SYM$ super-Yang--Mills,
\paper{hep-ph/9702424}{Phys. Lett. B \textbf{401}, 273 (1997)}.
\bibitem{boxes} L. Cesinger, A. Kardos, M. Klann, S. Moch, and O. Schnetz,
Pushing Feynman integrals to higher loops via direct parametric integration,
\arx{2611.39615}.
\bibitem{Bargiela} P. Bargiela,
Integrated unitarity for scattering amplitudes and the four-loop ladder Feynman integral,
\paper{2403.18047}{J. High Energy Phys. 05 (2025) 004}.
\bibitem{Brunello} G. Brunello, V. Chestnov, and B. Page,
Differential equations for Feynman integrals from higher residue pairings,
\arx{2611.32544}.
\bibitem{HSS} J. M. Henn, A. V. Smirnov, and V. A. Smirnov,
Analytic results for planar three-loop four-point integrals from a
Knizhnik--Zamolodchikov equation,
\paper{1306.2799}{J. High Energy Phys. 07 (2013) 128}.
\bibitem{Magic} J. M. Drummond, J. Henn, V. A. Smirnov, and E. Sokatchev,
Magic identities for conformal four-point integrals,
\paper{hep-th/0607160}{J. High Energy Phys. 01 (2007) 064}.
\bibitem{OffShell} S. He, X. Jiang, J. Liu, and Y.-Q. Zhang,
Notes on conformal integrals: Coulomb branch amplitudes, magic identities,
and bootstrap,
\paper{2502.08871}{Phys. Rev. D \textbf{112}, 076012 (2025)}.
\bibitem{Correlator} S. He and X. Jiang,
The four-loop stress-tensor correlator: Simplicity, OPE data and energy correlators,
\arx{2612.18437}.
\bibitem{BCJR} Z. Bern, J. J. M. Carrasco, H. Johansson, and R. Roiban,
The five-loop four-point amplitude of $\SYM$ super-Yang--Mills theory,
\paper{1207.6666}{Phys. Rev. Lett. \textbf{109}, 241602 (2012)}.
\bibitem{trop} G. Salvatori, The tropical geometry of subtraction schemes,
\arx{2406.14606}.
\bibitem{SubTropica} M. Giroux, S. Mizera, and G. Salvatori,
\href{https://github.com/SubTropica/SubTropica}{SubTropica},
\arx{2604.20954}. See also the
\href{https://github.com/SubTropica/SubTropica/tree/main/HyperFLINT}{HyperFLINT integration engine}.
\bibitem{tss} G. Salvatori, The tropical subtraction scheme,
\arx{2612.17265}.
\bibitem{Schnetz} O. Schnetz, Singular parametric integration,
\arx{2612.37029}.
\bibitem{Deligne} P. Deligne,
\href{https://doi.org/10.1007/978-1-4613-9649-9_3}{Le groupe fondamental de la droite projective moins trois points},
in \emph{Galois Groups over $\mathbb{Q}$}, edited by Y. Ihara,
K. Ribet, and J.-P. Serre, Math. Sci. Res. Inst. Publ. \textbf{16}
(Springer, New York, 1989), pp. 79--297, Sec.~15.
\bibitem{AHM} N. Arkani-Hamed, A. Hillman, and S. Mizera,
Feynman polytopes and the tropical geometry of UV and IR divergences,
\paper{2202.12296}{Phys. Rev. D \textbf{105}, 125013 (2022)}.
\bibitem{Brown} F. Brown, The massless higher-loop two-point function,
\paper{0804.1660}{Commun. Math. Phys. \textbf{287}, 925 (2009)}.
\bibitem{BrownLR} F. C. S. Brown, On the periods of some Feynman integrals,
\arx{0910.0114}.
\bibitem{Panzer} E. Panzer, Algorithms for the symbolic integration of
hyperlogarithms with applications to Feynman integrals,
\paper{1403.3385}{Comput. Phys. Commun. \textbf{188}, 148 (2015)}.
\bibitem{paramIBP} D. Artico and L. Magnea,
Integration-by-parts identities and differential equations for parametrised
Feynman integrals, \arx{2310.03939}.
\bibitem{PanzerVar} E. Panzer, On hyperlogarithms and Feynman integrals
with divergences and many scales,
\paper{1401.4361}{J. High Energy Phys. 03 (2014) 071}.
\bibitem{wheel} D. J. Broadhurst,
Evaluation of a class of Feynman diagrams for all numbers of loops and dimensions,
\href{https://doi.org/10.1016/0370-2693(85)90340-5}{Phys. Lett. B \textbf{164}, 356 (1985)}.
\bibitem{Sutton} R. S. Sutton,
\href{https://www.cs.utexas.edu/~eunsol/courses/data/bitter_lesson.pdf}{The Bitter Lesson}
(March 13, 2019).
\bibitem{sector} T. Binoth and G. Heinrich,
An automatized algorithm to compute infrared divergent multi-loop integrals,
\paper{hep-ph/0004013}{Nucl. Phys. B \textbf{585}, 741 (2000)}.
\bibitem{pySecDec} S. Borowka, G. Heinrich, S. Jahn, S. P. Jones,
M. Kerner, J. Schlenk, and T. Zirke,
pySecDec: A toolbox for the numerical evaluation of multi-scale integrals,
\paper{1703.09692}{Comput. Phys. Commun. \textbf{222}, 313 (2018)}.
\bibitem{pySecDec2} G. Heinrich, S. P. Jones, M. Kerner, V. Magerya,
A. Olsson, and J. Schlenk,
Numerical scattering amplitudes with pySecDec,
\paper{2305.19768}{Comput. Phys. Commun. \textbf{295}, 108956 (2024)}.
\bibitem{CSV} F. Cachazo, M. Spradlin, and A. Volovich,
Four-loop collinear anomalous dimension in $\SYM$ Yang--Mills theory,
\paper{0707.1903}{Phys. Rev. D \textbf{76}, 106004 (2007)}.
\bibitem{Dixon} L. J. Dixon, The principle of maximal transcendentality
and the four-loop collinear anomalous dimension,
\paper{1712.07274}{J. High Energy Phys. 01 (2018) 075}.
\bibitem{SAGEX} V. Del Duca and L. J. Dixon,
The SAGEX review on scattering amplitudes, Chapter 15: The multi-Regge limit,
\paper{2203.13026}{J. Phys. A \textbf{55}, 443016 (2022)}.
\bibitem{wedge} J. M. Henn, S. Moch, and S. G. Naculich,
Form factors and scattering amplitudes in $\SYM$ SYM in dimensional
and massive regularizations,
\paper{1109.5057}{J. High Energy Phys. 12 (2011) 024}.
\bibitem{BDP} B. Basso, L. J. Dixon, and G. Papathanasiou,
The origin of the six-gluon amplitude in planar $\SYM$ SYM,
\paper{2001.05460}{Phys. Rev. Lett. \textbf{124}, 161603 (2020)}.
\bibitem{BK} A. V. Belitsky and G. P. Korchemsky, Exact null octagon,
\paper{1907.13131}{J. High Energy Phys. 05 (2020) 070}.
\bibitem{Georgoudis} A. Georgoudis,
Large-spin structure constants of $\SYM$ SYM at any coupling,
\arx{2611.38154}.
\bibitem{BDT} B. Basso, L. J. Dixon, and A. G. Tumanov,
The three-point form factor of $\operatorname{Tr}\phi^3$ to six loops,
\paper{2410.22402}{J. High Energy Phys. 02 (2025) 034}.
\end{thebibliography}
\end{document}